\documentclass[10pt]{article}
\usepackage[letterpaper,top=0.73in,bottom=0.75in,left=0.70in,right=0.70in]{geometry}
\usepackage[T1]{fontenc}
\usepackage{lmodern}
\usepackage{microtype}
\usepackage{amsmath,amssymb,booktabs,graphicx}
\usepackage{siunitx}
\usepackage{xcolor}
\usepackage{authblk}
\usepackage{hyperref}

\hypersetup{
    colorlinks=true,
    linkcolor=blue!50!black,
    citecolor=blue!50!black,
    urlcolor=blue!50!black,
    pdftitle={Numerical Sensitivity of Cepheid Period-Change Diagnostics: A MESA--GYRE Benchmark},
    pdfauthor={Wafa Gull, Zuhoor Elahi, Christopher Sirola}
}
\usepackage{caption}
\usepackage[section]{placeins}\usepackage{dblfloatfix}\usepackage{balance}
\usepackage{enumitem}
\usepackage{titlesec}
\titleformat{\section}{\normalfont\large\bfseries}{\thesection}{0.5em}{}
\titleformat{\subsection}{\normalfont\normalsize\bfseries}{\thesubsection}{0.5em}{}
\titlespacing*{\section}{0pt}{1.4ex plus 0.5ex minus 0.2ex}{0.7ex plus 0.2ex}
\titlespacing*{\subsection}{0pt}{1.1ex plus 0.3ex minus 0.2ex}{0.6ex plus 0.2ex}
\usepackage[backend=biber,style=authoryear,sorting=nyt,maxcitenames=2,maxbibnames=5,doi=true,url=false,eprint=true,uniquelist=false]{biblatex}
\AtBeginBibliography{\sloppy\setlength{\emergencystretch}{3.5em}}

\title{Numerical Sensitivity of Cepheid Period-Change Diagnostics:\\A MESA--GYRE Benchmark}
\author[1,*]{Wafa Gull}
\author[1,2]{Zuhoor Elahi}
\author[1]{Christopher Sirola}

\affil[1]{Department of Physics and Astronomy, University of Southern Mississippi, Hattiesburg, MS, USA}
\affil[2]{Department of Physics, University of Karachi, Karachi, Pakistan}
\affil[*]{Corresponding author: wafa.gull@usm.edu}
\date{}
\long\def\PaperAbstractText{We examine the numerical reliability of local period-change diagnostics extracted from a $4.80\,M_\odot$ Cepheid evolutionary sequence computed with MESA and analyzed with GYRE. Ninety-eight consecutive evolutionary snapshots were linked to candidate adiabatic radial-mode frequencies. Tests varying the GYRE integration scheme and spatial grid show close agreement for selected periods at fixed stellar structures. By contrast, restarting MESA with an altered timestep control changes the local period-change estimate near original models 2179--2180 from $-0.002399$ to $+0.014937\,\mathrm{s\,yr^{-1}}$ at matched ages. At an illustrative period of $5.366\,\mathrm{d}$, the two branches give positive local slopes of $+0.131008$ and $+0.130310\,\mathrm{s\,yr^{-1}}$; this closeness does not constitute formal timestep convergence. A further period anomaly in the modified branch persists under GYRE-only refinements, while its physical origin remains undetermined. Both branches lie cooler than the approximate red instability-strip boundary prescribed in the archived MESA inputs at their diagnostic-period ages. Moreover, both modeled local slopes disagree in sign with published negative period-change rates for $\delta$ Cephei. We therefore present this track as a reproducibility-audited numerical-sensitivity benchmark, not an observationally calibrated Cepheid model. Robust astrophysical inference requires systematic MESA temporal and spatial convergence, full radial-mode tracking, and independently justified instability-strip membership.}
\makeatletter
\renewcommand{\maketitle}{%
  \twocolumn[{%
    \begin{@twocolumnfalse}
    \begin{center}
      {\LARGE\bfseries \@title\par}
      \vspace{0.75em}
      {\normalsize\@author\par}
    \end{center}
    \vspace{0.2em}
    \noindent\begin{minipage}{\textwidth}
      \small\noindent\textbf{Abstract.}\enspace\PaperAbstractText
    \end{minipage}\par
    \vspace{1.35em}
    \end{@twocolumnfalse}%
  }]%
}
\makeatother
\begin{document}
\maketitle

\section{Introduction}
Classical Cepheid pulsations couple observable variability to the internal structure and evolutionary histories of intermediate-mass stars. A gradual change in the pulsation period can provide a particularly direct, though not unambiguous, diagnostic of stellar evolution: as the radius, composition stratification, and mean density change, so do the oscillation eigenfrequencies. The sign of an observed secular period change is commonly discussed in relation to motion across the classical instability strip, but an interpretation requires more than a measurement of period alone. Both the evolutionary state and the pulsational stability of the selected stellar model must be established \parencite{Anderson2014,Anderson2016,Smolec2026III}.

Period-change predictions have been calculated using different evolutionary and pulsation frameworks. Rotation-dependent stellar structures and their period-change relations have been investigated with Geneva models \parencite{Anderson2014,Anderson2016}, while MESA evolutionary sequences coupled to its radial stellar pulsation module (RSP) have been used to study period changes for Magellanic Cloud Cepheids \parencite{EspinozaArancibia2022}. These results depend on physical assumptions, including convective-boundary mixing, chemical composition, and rotational transport, as well as the choice of instability-strip crossing. For samples of observed Cepheids, rotation and core overshooting alone do not necessarily reproduce the observed distribution of period-change signs \parencite{Miller2020}. Some observed O--C behavior may additionally depart from a simple evolutionary trend \parencite{Rathour2025}.

The reliability of any predicted derivative introduces a separate question. A pulsation period calculated accurately for a \emph{fixed} stellar structure need not generate an accurate derivative when neighboring structures are obtained from a time-dependent evolutionary calculation. Local finite differences can amplify structural irregularities, time-sampling choices, and changes in the correspondence between successive eigenmodes. Sensitivity to model microphysics and numerical controls has already been demonstrated for intermediate-mass MESA tracks, especially during core-helium burning \parencite{Ziolkowska2024}; this manuscript does not claim to discover that general effect. Instead, we examine whether apparently stable GYRE solutions at fixed snapshots can coexist with substantially different local period derivatives between closely related MESA evolutionary branches.

The recent Cepheid-model literature raises the standard for such a comparison. The multi-part MESA studies of Zió\l kowska, Smolec, and collaborators characterize evolutionary-track uncertainties, abundance sensitivities, instability-strip properties, crossing times, period-change relations, and the effects of overshooting and rotation \parencite{Ziolkowska2024,Ziolkowska2026II,Smolec2026III,Smolec2026IV}. Separately, \textcite{Farag2026} demonstrate self-consistent, nonlinear Cepheid pulsations during stellar evolution with MESA. Their method addresses a different physical problem from linear adiabatic post-processing, but makes clear why an accurately computed adiabatic eigenfrequency should not be equated with a fully predictive pulsating-star model.

Several related $\delta$ Cephei studies from the same research group use complementary approximations: fixed-$Q$ evolutionary periods, nonlinear MESA--RSP pulsations, opacity perturbations, and reconstructions of observed phase-dependent properties \parencite{Elahi2026Evolution,Elahi2026Nonlinear,Elahi2026Opacity,ElahiGull2026Empirical}. These are research-group preprints rather than independent tests of the present GYRE frequencies. Their different data products and physical assumptions are distinguished below.

The prototype $\delta$ Cephei offers an observational consistency test rather than a calibration target for this single-track study. Its measured period decreases according to independent timing and multi-observable analyses \parencite{Engle2014,Merand2015}; observational evidence for circumstellar mass loss provides further motivation for examining the limits of wind-free evolutionary benchmarks \parencite{Marengo2010,Matthews2012}. An approximate agreement with the observed period alone does not constitute agreement with the stellar instability state, secular derivative, or circumstellar physics.

We audit an existing $4.80\,M_\odot$ MESA--GYRE model family and formulate a deliberately restricted test. We (i) link evolutionary histories, profiles, and radial-mode candidates; (ii) quantify selected frequency changes under GYRE solver and grid refinements at fixed structures; (iii) compare paired MESA restart branches at matched stellar ages; and (iv) inspect anomaly intervals and the model--observation sign mismatch. The aim is a traceable example of numerical sensitivity in a period-change workflow, not a new rotation--mass-loss survey, a formal convergence proof, a uniquely identified instability-strip crossing, or a physical fit to $\delta$ Cephei.

\section{Previous modeling and position of the present benchmark}
\subsection{Evolutionary assumptions and period-change predictions}
An evolutionary period-change relation inherits uncertainty from the stellar track on which it is evaluated. In Geneva calculations, \textcite{Anderson2014} and \textcite{Anderson2016} connect rotation, metallicity, strip crossings, and pulsation diagnostics. \textcite{Miller2020} compare predicted period-change rates from models with rotation and convective-core overshooting against observed Cepheid populations and identify limitations of those two mechanisms alone. MESA/RSP calculations for the Large Magellanic Cloud \parencite{EspinozaArancibia2022} independently explore rotation and metallicity, deriving theoretical period-change relations with explicitly modeled instability-strip boundaries. These are broader physical-population investigations than the present single-model benchmark.

Of particularly direct relevance, \textcite{Ziolkowska2024} vary MESA physics choices and numerical resolution over Cepheid-relevant evolutionary tracks and find substantial uncertainty during core-helium burning. Their follow-up addresses abundances under related modeling assumptions \parencite{Ziolkowska2026II}. \textcite{Smolec2026III} provide MESA-based evolutionary and pulsational relations, including boundaries, crossing times, and period-change rates, while \textcite{Smolec2026IV} examine rotation-induced changes in blue loops and identify differences associated with the treatment of rotational mixing. Our study neither reproduces these systematic grids nor tests the same range of physics. Rather, it isolates an input-to-output sensitivity issue for one pre-existing evolutionary sequence and a single radial-mode selection protocol.

\subsection{Pulsation frameworks: what an adiabatic frequency establishes}
GYRE solves stellar oscillation eigenvalue problems and provides controlled numerical methods for computing mode frequencies and eigenfunctions \parencite{TownsendTeitler2013}. The present analysis uses selected \emph{adiabatic} radial-mode frequencies from GYRE applied to archived MESA stellar profiles. This separation makes it possible to change the numerical treatment of the pulsation eigenproblem without recomputing the underlying stellar structure, but it cannot determine whether a mode is driven, reaches observable amplitude, or yields a realistic light curve.

The scope is distinct from nonlinear approaches. MESA/RSP calculations have been used to infer Cepheid instability-strip and period relations \parencite{EspinozaArancibia2022,Smolec2026III}. More recently, \textcite{Farag2026} present self-consistent nonlinear classical-Cepheid pulsations during MESA stellar evolution by extending time-dependent convection with eddy-viscous damping and comparing against RSP. We do not test, supersede, or replicate that treatment. Its relevance here is conceptual: linear adiabatic mode diagnostics and self-consistent nonlinear pulsation evolution answer different scientific questions and should not be conflated.

\subsection{Related \texorpdfstring{$\delta$}{delta} Cephei studies from the same research group}
Four companion arXiv preprints examine distinct aspects of the same target. 

\textcite{Elahi2026Evolution} estimate the periods along MESA evolutionary tracks using a fixed pulsation constant, $Q=0.033\,\mathrm{d}$. Their reported preferred clean-blueward nonrotating, no-wind model has $M=5.90\,M_\odot$ and $Z=0.012$ and yields $\dot P=-0.2460\,\mathrm{s\,yr^{-1}}$, still differing in magnitude from the adopted negative observed rate. The current work instead analyzes a $4.80\,M_\odot$, $Z=0.014$ archived track with periods extracted from linear adiabatic GYRE frequencies. In particular, its instability-edge and derivative diagnoses concern different models and numerical procedures; results from the companion study must not be presented as independent confirmation of this benchmark.

\textcite{Elahi2026Nonlinear} use MESA--RSP to explore nonlinear period matching, amplitude regulation, and criteria for accepting a stable pulsation model. Their emphasis on late-cycle behavior illustrates why a precise agreement in period alone is not a sufficient model-acceptance criterion; our GYRE eigenfrequencies do not calculate nonlinear amplitudes or cycle stability. \textcite{Elahi2026Opacity} hold a nonlinear MESA--RSP configuration fixed while comparing high-temperature opacity choices and associated period and growth diagnostics. That is a \emph{microphysics} sensitivity experiment, not a measurement of MESA evolutionary-timestep convergence, and our present test does not vary opacity tables.

Finally, \textcite{ElahiGull2026Empirical} combine observed Johnson-$V$ photometry, radial velocities, and published SPIPS temperature curves to reconstruct phase-dependent pulsation properties. Those measurements provide complementary observational context for the pulsation state, but their phase-domain reconstruction does not independently establish the secular period-change rate used here. All four works are cited in their current arXiv-preprint form; the present paper does not assert journal publication or independent validation for them. Shared target selection and authorship should not be conflated with identical stellar structures, common run provenance, or statistical independence.

\subsection{Observational constraints and the deliberately limited model}
The prototype $\delta$ Cephei has a measured decreasing pulsation period \parencite{Engle2014,Merand2015}; the broader Galactic O--C record shows why period-change rates must be connected to correctly defined observational columns and uncertainties \parencite{Csornyei2022}. In interpreting timing variations, non-evolutionary variability may complicate the relation between the measured O--C curvature and smooth stellar evolution \parencite{Rathour2025}. Infrared and H\,{\sc i} evidence for circumstellar material around $\delta$ Cephei \parencite{Marengo2010,Matthews2012} also makes a no-wind benchmark physically incomplete. More generally, pulsation-enhanced mass-loss mechanisms and evolution with enhanced mass loss have been considered in the Cepheid literature \parencite{NeilsonLester2008,Neilson2012}.

We therefore use the observed period and period-change sign to \emph{reject an overstrong model-identification claim}, not to tune this track to the prototype. The archived benchmark does not vary rotation or wind prescriptions, does not calculate nonlinear growth or amplitudes, and does not establish a fully converged derivative. Its specific contribution is the side-by-side numerical audit of fixed-structure GYRE repeatability and changed-evolution local derivatives, together with a documented negative observational sign check.

\section{Computational material and methods}
\subsection{Evolutionary-track provenance}
The stellar evolution calculations use the MESA framework; the foundational MESA code papers describe its development across multiple releases \parencite{Paxton2011,Paxton2013,Paxton2015,Paxton2018,Paxton2019,Jermyn2023}. GYRE's numerical formulation is described by \textcite{TownsendTeitler2013}. Our source-tree evidence identifies MESA r26.4.1, while the exact historical GYRE executable version has not yet been independently established from the retained environment. We report the former as source-tree evidence and do not substitute the current GYRE software revision for the missing historical record.

The audited model family has an input mass of $4.80\,M_\odot$. Its dense subsection consists of 98 consecutive MESA model numbers, 2153--2250. A MESA history row, profile number, and GYRE summary were linked explicitly for each model; the selected $\ell=0$, $n_{\rm pg}=1$ frequency was treated as a \emph{candidate} fundamental radial mode. The available summaries and mode-order labels support this assignment at the examined points but do not substitute for uninterrupted eigenfunction tracking over the entire evolution.

The archived input text specifies an initial helium mass fraction $Y=0.280$, metallicity $Z=0.014$, mixing-length parameter $\alpha_{\rm MLT}=1.8$, and exponential overshoot parameters $f=0.010$, $f_0=0.005$ for the two enumerated boundaries. The named hot and cool wind schemes are empty and the Reimers, de Jager, and Dutch wind scaling factors are written as zero. These are documented input values, not proof of every effective runtime control or of the historical executable build. No mass-loss or rotation parameter variations are examined in this benchmark.

A separate validation experiment restarted MESA from photo snapshots associated with original models 2150 and 2200. Control branches were compared against branches with modified timestep settings, including a reduced \texttt{time\_delta\_\allowbreak coeff}. The control and altered branches were evaluated at matched stellar ages, rather than by equating their MESA model numbers. As the resulting number of evolutionary steps was not uniformly larger in the modified branches, these comparisons are properly called a \emph{sensitivity test}, not a formally converged timestep-extrapolation sequence. The relevant MESA control is documented in the MESA reference \footnote{\url{https://docs.mesastar.org/en/26.4.1/reference/controls.html}; documentation associated with the MESA release, accessed 23 October 2026.}.

\subsection{Mode periods and local period-change estimates}
GYRE output settings specify frequencies in cycles per day in the inertial frame. For a positive real mode frequency $\nu$ the candidate period in days is
\begin{equation}
 P=\nu^{-1}.
 \label{eq:period}
\end{equation}
For evolutionary ages in years, local derivatives of $P$ in days were converted to seconds per year using
\begin{equation}
 \dot P\,[\mathrm{s\,yr^{-1}}]=86400\,\frac{\mathrm{d}P\,[\mathrm{d}]}{\mathrm{d}t\,[\mathrm{yr}]}.
 \label{eq:dpdt}
\end{equation}
Three-point uneven-grid differences and five-point local regressions were evaluated in the dense sequence. Local two-point derivatives are useful for anomaly diagnosis but are not interpreted as global secular rates. When comparing restart branches, interpolation to the same reference age introduces an additional, unquantified approximation.

The age at which the model period reaches $5.366\,\mathrm{d}$ is interpolated separately on each branch. The quoted local slope is the secant slope of the bracketing GYRE periods; it is not a continuous-time derivative from a fitted evolutionary law. This diagnostic-period crossing must not be confused with an instability-strip boundary crossing.

The effective pulsation constant is reported as
\begin{equation}
\begin{aligned}
 Q &= P\sqrt{\frac{M/M_\odot}{(R/R_\odot)^3}}, \\
 \mathrm{d}\ln P &= \mathrm{d}\ln Q
 +\tfrac32\mathrm{d}\ln R\\
 &\qquad-\tfrac12\mathrm{d}\ln M.
\end{aligned}
\label{eq:q}
\end{equation}
Equation~\eqref{eq:q} is an identity derived from the computed $P$, $M$, and $R$; it does not independently establish the physical origin of any change in $Q$.

Unlike the fixed-$Q$ evolutionary estimator used in the group's companion MESA-track analysis \parencite{Elahi2026Evolution}, the period in Equation~\eqref{eq:period} is derived from the computed GYRE mode frequency. The resulting effective $Q$ may change between snapshots; neither procedure alone supplies a nonadiabatic stability test.

\subsection{GYRE-only numerical tests}
At selected fixed stellar snapshots, radial frequencies were recalculated with an alternative integration scheme (\texttt{MAGNUS\_\allowbreak GL4}) and finer GYRE spatial grids. The targeted model-2221 test includes models 2220--2222 and an explicitly refined grid. Eigenfunction-shape overlaps, where available, are phase invariant after normalization on a common fractional-radius coordinate. Agreement of such quantities tests pulsation-side repeatability at a \emph{fixed input stellar model}; it cannot test MESA evolutionary-time convergence or independently establish mode identity.

\section{Results}
\subsection{Initial evolutionary sequence and derivative sensitivity}
The dense sequence has 98 consecutive models, permitting 96 three-point local derivative estimates and 94 five-point regression estimates. Of the 94 comparable locations, 18 differ by more than 20\% between the two estimators. This threshold is a practical screening rule rather than a physical uncertainty. Most calculated candidate periods increase with age and decreasing effective temperature; a local decrease occurs near original models 2179--2180. The crossing number of this redward segment has not yet been established from the full track.

\subsection{An original negative period-change rate that changes sign}
The original/control calculation at the reference ages corresponding to models 2179--2180 yields $\dot P=-0.002399\,\mathrm{s\,yr^{-1}}$ as a two-point diagnostic. At the \emph{same ages}, the modified-timestep branch yields $+0.014937\,\mathrm{s\,yr^{-1}}$. This sign change is the principal evolutionary-side numerical sensitivity identified by the present experiment. Earlier GYRE scheme and spatial-refinement tests preserved the original negative period difference, showing that pulsation-solver stability alone did not validate the evolutionary derivative.

\subsection{An illustrative reference-period crossing}
At the diagnostic reference period $P=5.366\,\mathrm{d}$, the control and modified branches give interpolation ages of $114.832645$ and $114.823248$ Myr, respectively. Their local bracketing slopes are $+0.131008$ and $+0.130310\,\mathrm{s\,yr^{-1}}$, a difference of about 0.53\% relative to the control value. These are two local interpolated estimates only; the match is not a convergence uncertainty and is not an observational fit to $\delta$ Cephei.

\begin{figure*}[!t]
\centering\includegraphics[width=0.93\textwidth]{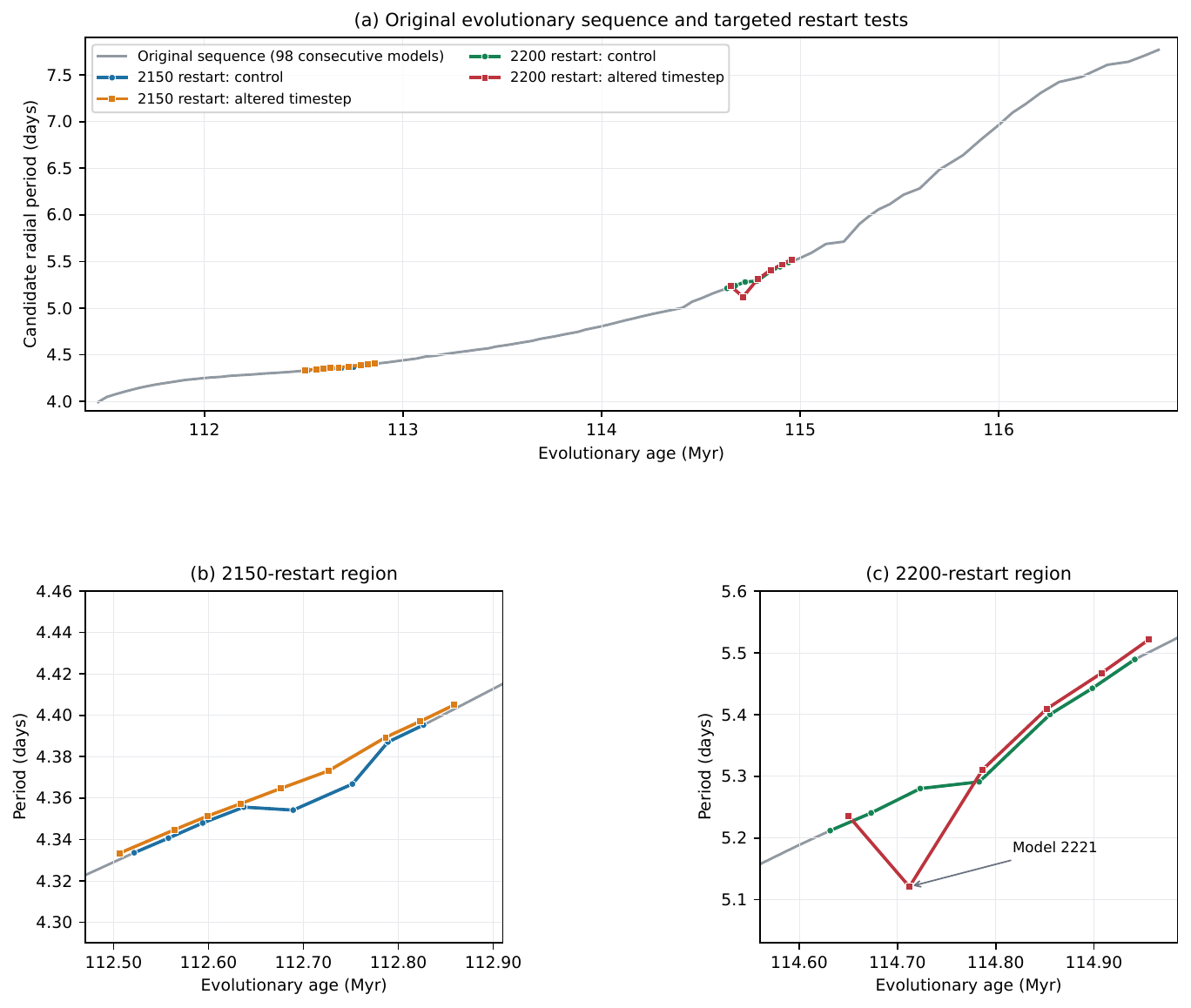}
\caption{Original candidate radial-mode periods from 98 consecutive MESA--GYRE snapshots (gray curve; models 2153--2250), with selected control and modified-timestep restart calculations overlaid. Panels (b) and (c) enlarge the two distinct restart regions. The apparent separation between restart segments in panel (a) reflects targeted selection of GYRE profiles, not a discontinuity in the original evolutionary sequence. The anomalous modified-branch model 2221 is indicated in panel (c); its physical origin remains unresolved. Lines connecting the restart snapshots are visual guides; they do not establish convergence of secular period derivatives.}
\label{fig:branches}
\end{figure*}

\subsection{Persistence of the modified-branch model-2221 anomaly}
In the modified-timestep branch, the candidate period falls from $5.23573775\,\mathrm{d}$ at model 2220 to $5.12102213\,\mathrm{d}$ at model 2221, then rises to $5.31075591\,\mathrm{d}$ at model 2222. Recalculating all three snapshots using the alternative GYRE scheme and a finer spatial grid leaves this pattern intact (Table~\ref{tab:gyre}). The maximum absolute relative period difference between an original GYRE result and either rerun is $6.81\times10^{-6}$. This demonstrates selected solver-level repeatability at fixed stellar structure, not physical confirmation of the anomaly.

\begin{table}[!tbp]
\centering\small
\caption{Candidate radial-mode periods from targeted GYRE-only reruns of the modified MESA branch. All entries are in days.}
\label{tab:gyre}
\resizebox{\columnwidth}{!}{\begin{tabular}{rrrr}\toprule
Model & Original (d) & MAGNUS\_GL4 (d) & Finer grid (d) \\
\midrule
2220 & 5.23573775 & 5.23577339 & 5.23576583 \\
2221 & 5.12102213 & 5.12104181 & 5.12103947 \\
2222 & 5.31075591 & 5.31077067 & 5.31076403 \\
\bottomrule\end{tabular}
}
\end{table}

\begin{figure}[!tbp]
\centering\includegraphics[width=0.88\linewidth]{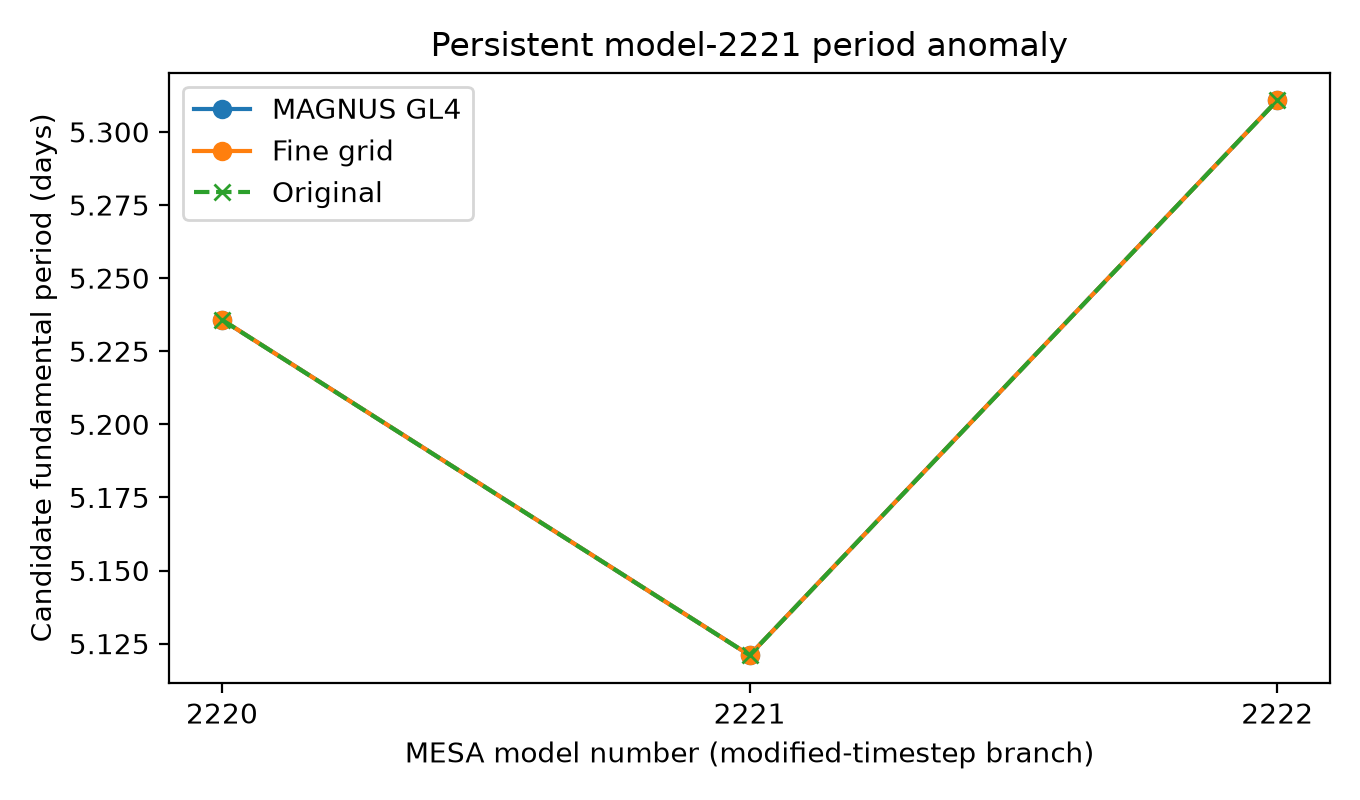}
\caption{Candidate period drop at modified-branch model 2221 followed by recovery at model 2222. The original, alternative-scheme, and finer-grid calculations follow nearly the same trend.}
\label{fig:anomaly}
\end{figure}

\subsection{Bulk stellar-structure behavior around model 2221}
The uploaded MESA history contains entries for modified-branch models 2219--2223 (Table~\ref{tab:structure}). Between models 2220 and 2221, radius increases by $0.502\%$, luminosity increases by $0.097\%$, effective temperature decreases by $0.226\%$, and the number of spatial zones increases from 1416 to 1422. In contrast, the candidate pulsation period decreases by about $2.19\%$ and the inferred $Q$ decreases by approximately $2.9\%$. The overtone-to-fundamental frequency ratio changes by roughly $5.3\%$, and the previously calculated adjacent eigenfunction overlap was $0.994545$. These numerical facts identify model 2221 as a sensitive point, but the relatively smooth global radius and temperature trends cannot exclude changes in the internal stratification or mode correspondence.

\begin{table*}[!t]
\centering\footnotesize
\caption{Direct MESA-history quantities for the modified-timestep branch. Here $Y_{\rm c}$ is central helium mass fraction and $M_{\rm He}$ is the tabulated helium-core mass.}
\label{tab:structure}
\resizebox{0.96\textwidth}{!}{\begin{tabular}{rrrrrrrr}
\toprule
Model & Age (Myr) & $R/R_\odot$ & $T_{\rm eff}$ (K) & $\log(L/L_\odot)$ & Zones & $Y_{\rm c}$ & $M_{\rm He}/M_\odot$ \\
\midrule
2219 & 114.59840 & 42.180 & 5335 & 3.11360 & 1415 & 0.22910 & 1.0289 \\
2220 & 114.65011 & 42.339 & 5325 & 3.11349 & 1416 & 0.22449 & 1.0294 \\
2221 & 114.71216 & 42.551 & 5313 & 3.11390 & 1422 & 0.22415 & 1.0303 \\
2222 & 114.78662 & 42.782 & 5298 & 3.11357 & 1411 & 0.21753 & 1.0315 \\
2223 & 114.85186 & 43.072 & 5279 & 3.11313 & 1408 & 0.21172 & 1.0319 \\
\bottomrule
\end{tabular}
}
\end{table*}

\begin{figure}[!tbp]
\centering\includegraphics[width=0.81\linewidth]{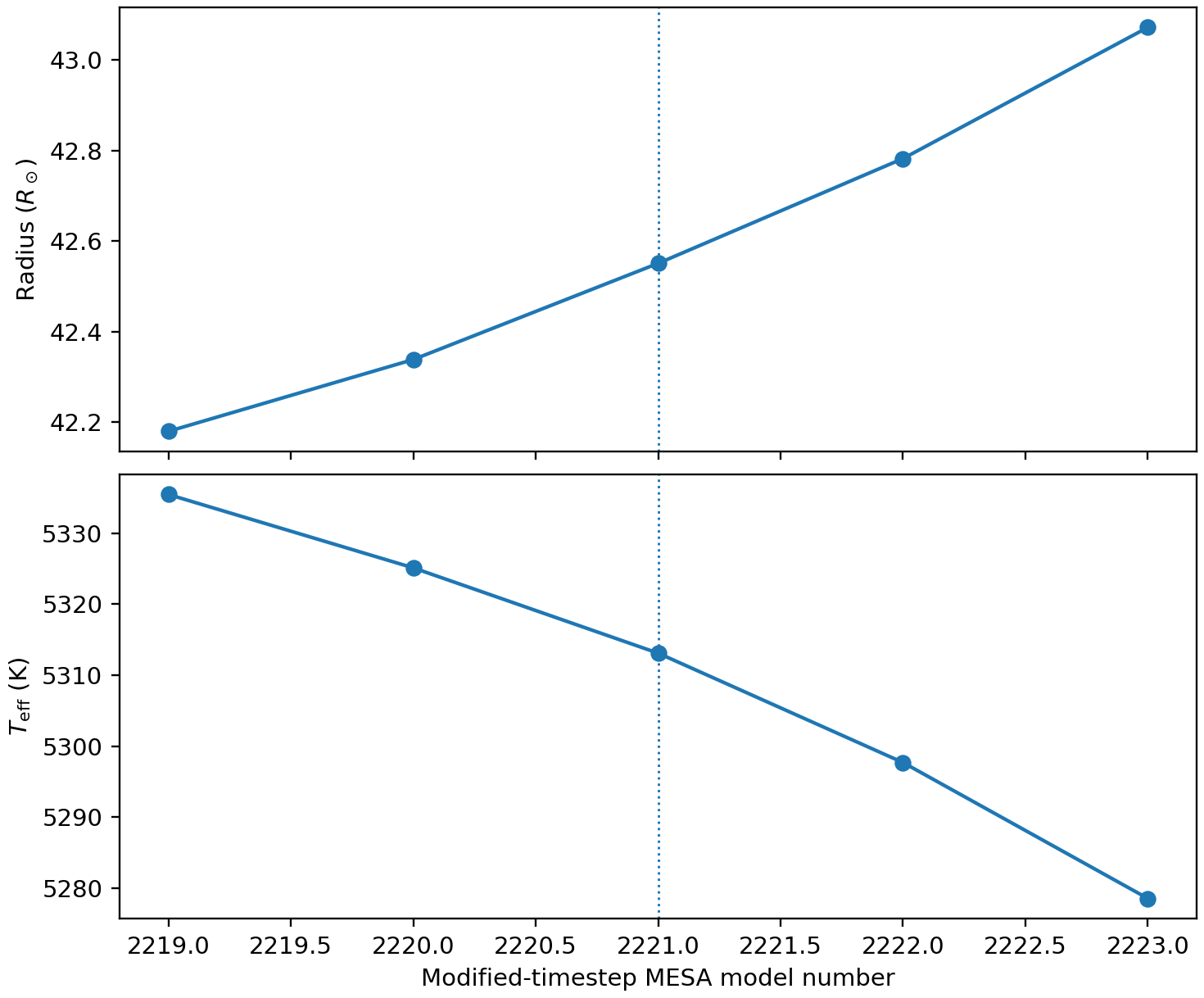}
\caption{MESA-history radius and effective temperature for models 2219--2223 of the modified-timestep branch, with model 2221 marked by a vertical dotted line. Bulk photospheric trends do not show a comparable sudden change to the pulsation period.}
\label{fig:structure}
\end{figure}

\subsection{Position relative to the inlist-defined approximate instability strip}
\label{sec:approxedges}
The original MESA input specifies eight numerical coordinates for
two linear approximations to the instability-strip boundaries. The
associated formulae also appear in the archived Fortran source. For
model luminosity
$\ell=\log_{10}(L/L_\odot)$, the resulting approximate edge temperatures are
\begin{equation}
\begin{split}
 \log T_{\rm blue}(\ell)&=T_2+\frac{\ell-L_2}{L_1-L_2}(T_1-T_2),\\
 \log T_{\rm red}(\ell)&=T_4+\frac{\ell-L_4}{L_3-L_4}(T_3-T_4),
\end{split}
\end{equation}
where $(T_1,L_1)=(3.76,4.5)$, $(T_2,L_2)=(3.83,2.4)$,
$(T_3,L_3)=(3.65,4.5)$, and $(T_4,L_4)=(3.77,2.4)$.
These lines are \emph{approximate controls used by the model setup},
not observationally calibrated instability-strip boundaries.

Table~\ref{tab:inlistedges} evaluates the red-edge relation using the
\emph{original} MESA-history luminosities and effective temperatures.
Models 2179 and 2180 fall inside the inlist-defined temperature interval,
whereas models 2224 and 2225 are cooler than the specified red edge.
The latter snapshots bracket the numerical reference-period estimate
near $5.366\,\mathrm{d}$. Their position further limits the physical
interpretation of that numerical agreement with the observed period.
The inferred positions depend on the approximate prescribed edges and
are \emph{not} nonadiabatic stability classifications.

\begin{table*}[!t]
\centering\small
\caption{Selected \emph{original-branch} MESA snapshots compared with
 the inlist-defined approximate red edge (all temperatures in logarithmic dex).
 The positions are not instability-strip crossing numbers.}
\label{tab:inlistedges}
\begin{tabular}{rSSSl}
\toprule
{Model} & {$\log T_{\rm eff}$} & {$\log T_{\rm red}$} & {$\log T_{\rm eff}-\log T_{\rm red}$} & Position \\
\midrule
2179 & 3.74623 & 3.72979 & +0.01643 & Within \\
2180 & 3.74609 & 3.72976 & +0.01632 & Within \\
2200 & 3.73981 & 3.72938 & +0.01044 & Within \\
2219 & 3.72808 & 3.72923 & -0.00115 & Cool side \\
2224 & 3.72439 & 3.72921 & -0.00482 & Cool side \\
2225 & 3.72275 & 3.72924 & -0.00649 & Cool side \\
\bottomrule
\end{tabular}

\end{table*}

\begin{figure}[!tbp]
\centering\includegraphics[width=0.88\linewidth]{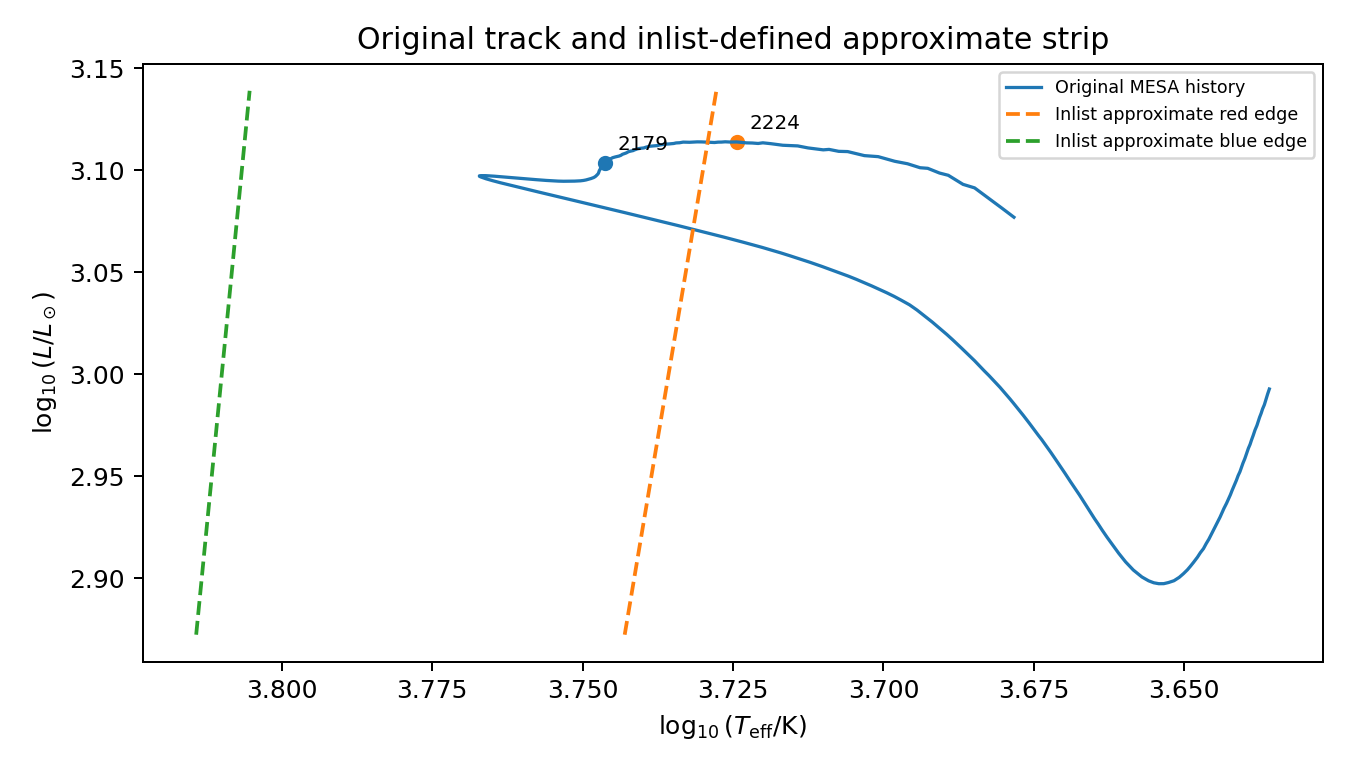}
\caption{Original MESA history in the H--R diagram with the \emph{approximate}
 boundaries explicitly defined in the stored stellar-evolution input. These
 are internal input-control edges, not empirical or nonadiabatic boundaries.
 The H--R temperature axis increases to the left.}
\label{fig:inedges}
\end{figure}

\subsection{Approximate-edge positions at matched diagnostic periods}
An independent matched-age analysis evaluated the MESA histories of the control and modified-timestep restart branches at the two interpolated $P=5.366\,\mathrm{d}$ ages. Table~\ref{tab:stage27branch} records the position of each branch relative to the \emph{same prescribed input boundary}, rather than substituting original-track structures for the actual restart structures. The assigned positions do not determine mode growth rates or a crossing ordinal.

\begin{table*}[!t]
\centering\small
\caption{Positions of the two MESA photo-restart branches at their linearly interpolated diagnostic periods. The boundary is the inlist-defined approximation; no instability criterion is evaluated.}
\label{tab:stage27branch}
\begin{tabular}{lrrl}
\toprule
At $P=5.366$ d & Age (Myr) & $\log T_{\rm eff}-\log T_{\rm red}$ & Position\\
\midrule
Control branch & 114.832645 & -0.005966 & Cool of red\\
Modified branch & 114.823248 & -0.006037 & Cool of red\\
\bottomrule
\end{tabular}

\end{table*}

\subsection{Published period changes and model--observation comparison}
\label{sec:observational}

The published timing analyses of the prototype $\delta$ Cephei yield
negative secular period-change rates. \textcite{Engle2014}
report $\dot P=-0.1006\pm0.0002\,\mathrm{s\,yr^{-1}}$ from
photometric times of maximum light, while the SPIPS analysis of
\textcite{Merand2015} gives
$\dot P=-0.069\pm0.033\,\mathrm{s\,yr^{-1}}$
(the value and precision are from their Table~3).
The latter study reports a fitted period of
$5.3662906\pm0.0000061\,\mathrm{d}$; our chosen
$5.366\,\mathrm{d}$ is an illustrative rounded period,
not an independent joint fit to the observed properties.

\begin{table*}[!t]
\centering\small
\caption{Published $\delta$ Cephei period-change rates and local
bracketing slopes for the selected MESA--GYRE benchmark.
The uncertainties are published \emph{observational} uncertainties;
none has been assigned to the model slopes. All rates are
$\mathrm{s\,yr^{-1}}$.}
\label{tab:observational}
\begin{tabular}{llc}
\toprule
Source & Method & $\dot P\;(\mathrm{s\,yr^{-1}})$\\
\midrule
Engle et al. (2014) & Observed O--C & $-0.1006\pm0.0002$\\
M\'erand et al. (2015) & Observed SPIPS & $-0.069\pm0.033$\\
Control model & Bracketing slope & $+0.131008$\\
Modified-timestep model & Bracketing slope & $+0.130310$\\
\bottomrule
\end{tabular}

\end{table*}

Table~\ref{tab:observational} shows that both local benchmark slopes
have the opposite sign from both published observational estimates.
The control and modified-branch slopes differ from the central
Engle et al.\ rate by
$+0.231608$ and $+0.230910\,\mathrm{s\,yr^{-1}}$,
respectively. These differences are descriptive, \emph{not}
statistical significances: the model uncertainty and covariance,
mode-tracking uncertainty, and full evolutionary convergence have
not been established. The selected redward segment is therefore
\emph{not} a successful physical fit to the observed decreasing
period of $\delta$ Cephei.

The group's semi-empirical reconstruction \parencite{ElahiGull2026Empirical} uses phase-dependent observational information, and should not be read as a second independent secular-$\dot P$ determination. It neither removes the sign disagreement nor supplies a modeled uncertainty for the present evolutionary sequence.

\textcite{Csornyei2022} also provide a large
Galactic-Cepheid O--C catalog, with a machine-readable
\texttt{dP/dt} column explicitly defined in units of
$0.01\,\mathrm{d\,yr^{-1}}$.
The current local audit indexed $15$ derived CSV files,
none of which exposed a recognized stellar-identifier column
and therefore none supplied a verified $\delta$ Cephei row for
this paper. We do not infer an additional observation from these
non-matches or interpret their absence as evidence that the
original catalog lacks the star. No catalog rate has been mixed
with the literature rates above without source-level unit checks.

\section{Interpretation and limitations}
\subsection{Relation to recent Cepheid-evolution and pulsation studies}
The interpretation of this numerical benchmark must be read against existing uncertainty analyses. \textcite{Ziolkowska2024} already establish that MESA evolutionary tracks can respond substantially to changes in physics and numerical setup, and \textcite{Smolec2026III} directly model Cepheid period-change rates and crossing-related observables using an extensive MESA/RSP grid. We therefore claim neither priority for discovering evolutionary-track sensitivity nor a new global theory of period change. The distinctive evidence reported here concerns the \emph{contrast}: at a fixed snapshot, changing selected GYRE solver options barely shifts the candidate frequency, whereas altering one MESA restart branch changes an adjacent-age finite-difference period derivative, even reversing its sign in the tested interval.

The distinctions from contemporaneous work by members of the same group are also material. The fixed-$Q$ evolutionary search \parencite{Elahi2026Evolution} explores a different model and period estimator; nonlinear MESA--RSP experiments \parencite{Elahi2026Nonlinear} test different pulsation diagnostics; and an opacity-variation study \parencite{Elahi2026Opacity} isolates an input-microphysics change. These are complementary questions, not repeat measurements of the same benchmark or corroborating estimates of its numerical uncertainty.

This contrast is scientifically useful as a reproducibility diagnostic, but its quantitative generality is unknown. One mass and one initial composition cannot support a population-level inference. The sign-changing derivative is not a calibrated uncertainty bound, because the modified coefficient did not guarantee monotonically smaller actual evolutionary steps. Neither the internal mode continuity nor the complete red-/blue-edge stability of the sequence has been established. The present work is consequently narrower than the rotation and overshooting calculations of \textcite{Anderson2016,Miller2020,Smolec2026IV}, and is not a substitute for the fully coupled nonlinear pulsation calculations of \textcite{Farag2026}.

\subsection{Physical interpretation and outstanding numerical checks}
The GYRE calculations considered here are adiabatic linear oscillation
solutions. They constrain selected eigenfrequencies, but do not by themselves
predict the amplitudes, growth rates, or observable instability of a Cepheid
mode. Consequently, a radial-mode period falling near the observed period
is not sufficient to identify an instability-strip crossing or to validate
a physical model of the observed star.

The evidence establishes a useful division between two sources of numerical variation. At a fixed stellar structure, modest GYRE scheme changes and tested grid refinements leave the candidate mode period nearly unchanged. Across distinct MESA evolution branches, some local period derivatives change appreciably, including the sign reversal near the original model-2179 interval. The modified-branch model-2221 frequency anomaly is also repeatable under GYRE recalculation. In the absence of controlled MESA time-\emph{and} mesh-refinement sequences, the cause of this feature cannot be assigned confidently to physical stellar evolution.

Two types of follow-up evidence are needed before claiming a robust $\dot P$ prediction for $\delta$ Cephei. First, the full evolutionary history should be used to establish instability-strip crossings and the physical state of the selected snapshots; a redward local temperature slope alone does not determine a crossing ordinal. Second, the published period-change measurements compared in Section~\ref{sec:observational} are independently sourced, but a physically motivated multi-observable calibration and a defensible model-error budget are still lacking. The present 5.366-day reference is an illustrative period constraint, not an independently documented observational fit. Rotation and mass loss also remain unvaried in this single-track benchmark and cannot be inferred from these numerical tests. In particular, the mass-loss evidence for the actual $\delta$ Cephei system \parencite{Matthews2012} does not justify assigning a wind rate to our input configuration.

The solver-execution provenance, input files, and raw GYRE HDF5 outputs should accompany a submission-ready archive. The reported quantities were cross-checked using retained oscillation summaries and stellar-structure histories; the six targeted GYRE rerun periods and associated stellar-history values are summarized independently here. The audit is not a complete rerun of the stellar evolution computation.

\section{Conclusions}
The audited MESA--GYRE sequence provides a traceable numerical benchmark for radial period-change diagnostics. Three main findings follow. First, the negative original local derivative near models 2179--2180 is not stable under the tested change in MESA evolutionary settings. Second, the local slopes bracketing an illustrative period of $5.366\,\mathrm{d}$ are close for two selected restart branches, but this agreement cannot be treated as formal convergence. Third, the modified-branch model-2221 anomaly persists under independent GYRE numerical schemes and spatial refinement despite comparatively smooth changes in bulk stellar properties. These outcomes justify treating the anomalous derivatives as numerical diagnostics rather than established physical secular period-change measurements. The model slopes disagree in sign with the published negative period-change rates of $\delta$ Cephei; therefore this redward sequence is retained as a numerical-sensitivity benchmark, not an observational fit. The diagnostic-period snapshots also lie cooler than the approximate red edge specified in the original MESA inlist, a model-control result that does not itself determine modal stability or a crossing number. Full evolutionary-state assignment, independent mode tracking, and controlled MESA timestep and mesh convergence remain necessary for a physical interpretation.

\section*{Data and computational availability}
The retained internal audit archives contain intermediate frequency summaries, numerical-comparison tables, selected scripts, figures, and input-file snapshots; they do not constitute a complete portable release of every evolutionary model, restart photo, binary executable, or runtime library. A permanent public repository identifier has not been assigned. End-to-end replication requires effective layered MESA and GYRE configurations, locally compiled extensions, software version and build information, restart lineage, original stellar models, and the analysis scripts. Reported extracted numbers can be checked against the project audit archives, but independent full rerunning has not yet been established.

\appendix
\FloatBarrier
\small

\section{Evidence hierarchy and reproducibility scope}\label{app:evidence}
The calculations support three distinct levels of inference. First, the six
targeted GYRE recalculations test the numerical stability of selected
\emph{pulsation frequencies at fixed stellar structures}. They do not
probe the sensitivity of those stellar structures to MESA controls.
Second, the paired photo-restart and matched-age pulsation calculations assess
\emph{evolutionary-branch sensitivity} by comparing model periods at
matching ages, but they are not a Richardson-style timestep convergence
study because the realized timestep sequence was not systematically
refined in all regions. Third, the comparison with independent published
period-change measurements is an \emph{observational sign check}, not a
physical calibration; the modeled uncertainty has not been established.

\begin{table*}[!t]
\centering\footnotesize
\caption{Scientific claim status for the audited benchmark. ``Supported'' means
that the cited archived numerical evidence backs the restricted claim; it
is not a statement of astrophysical validation.}
\label{tab:evidence}
\begin{tabular}{p{0.40\textwidth}p{0.16\textwidth}p{0.32\textwidth}}
\toprule
Claim & Assessment & Evidence / missing test\\
\midrule
Fixed-structure GYRE rerun agreement & Supported & Scheme and grid reruns\\
Model-2179 local derivative is evolution-sensitive & Supported & Matched-age branch comparison\\
Model-2221 anomaly persists in tested GYRE variants & Supported & Rerun frequency spectra\\
Modeled and observed $\dot P$ have opposite signs & Supported & Published observations and GYRE periods\\
Formal MESA convergence & Not established & Time and mesh study\\
Crossing ordinal and global mode identity & Not established & Full track and eigenfunctions\\
\bottomrule
\end{tabular}
\end{table*}

\subsection{Provenance and independent replication}
The retained computational audit archives hold extracted tables,
selected run logs, and/or mode summaries. The checksum-based provenance manifest
records SHA-256 checksums for the archives available when this manuscript
was compiled. These files support verification of \emph{reported extracted
numbers}; they are not a substitute for the full MESA source inlists,
software versions, stellar evolution executables, environment, and every
intermediate structure necessary for end-to-end rerunning. We therefore do
not claim that a third party can reproduce the full evolutionary sequences
from these upload archives alone.

\subsection{Interpretive limits}
A redward local $T_{\rm eff}$ trend is not a unique instability-strip
crossing identification. The two-point period derivatives reported in the
benchmark do not have quantified model-physics or numerical error bars.
The period $5.366\,\mathrm{d}$ was a diagnostic selection, rather than an
independently fitted set of pulsation and stellar observables. Accordingly,
the numerical stability of individual pulsation frequencies does not imply
a validated secular $\dot P$ prediction for $\delta$ Cephei.

\section{Input controls and execution provenance}
The machine-side input-configuration audit inventories the inlist files, their
SHA-256 checksums, explicitly written numerical controls, and software
version-file evidence where available. An explicitly written inlist entry
should not automatically be interpreted as the effective runtime value:
MESA may read layered inlists, and controls can be changed programmatically.
The audit therefore labels these values as \emph{textual evidence only}.
Selected small source-control files are preserved in the internal provenance
archive, while binary restart photos, full stellar structures, and the
complete original MESA/GYRE installation are not included. We do not claim
that the upload package alone is an end-to-end rerunnable computational
release. A journal archive will require the version-pinned application
sources, effective inlists, compiled extensions, original restart lineage,
and an appropriate public data repository.

\section{Provenance and numerical evidence}\label{app:provenance}
The retained stellar-structure and pulsation diagnostics archive includes a numerical report, an independently verified GYRE table, selected MESA structural measurements, manuscript source, and two figures. The companion computational archives preserve the MESA restart comparisons and selected GYRE outputs. The stellar-structure figure and its corresponding LaTeX table were regenerated from the archived structure CSV. These packages establish the sources of the present claims, not necessarily the operational version of every past executable or runtime environment variable. Validation of full software versions and immutable input-to-output lineage remains part of a submission reproducibility package.

\printbibliography[title={References}]
\end{document}